\documentclass[aps,prb,reprint,10pt,amsmath,amssymb,superscriptaddress,floatfix,longbibliography]{revtex4-2}
\usepackage[T1]{fontenc}
\usepackage[utf8]{inputenc}
\usepackage{lmodern,microtype,graphicx,bm}
\usepackage[hidelinks]{hyperref}

\begin{document}
\title{Retarded magnon backaction and mode selection in a chiral soliton lattice}

\author{Shuai Zhang}
\affiliation{National Laboratory of Solid State Microstructures and School of Physics, Nanjing University, Nanjing 210093, China}

\author{Mingwei Wu}
\affiliation{National Laboratory of Solid State Microstructures and School of Physics, Nanjing University, Nanjing 210093, China}

\author{Jiarui Niu}
\affiliation{National Laboratory of Solid State Microstructures and School of Physics, Nanjing University, Nanjing 210093, China}

\author{Zeyi Zhu}
\affiliation{National Laboratory of Solid State Microstructures and School of Physics, Nanjing University, Nanjing 210093, China}

\author{Haoxiang Xu}
\affiliation{National Laboratory of Solid State Microstructures and School of Physics, Nanjing University, Nanjing 210093, China}

\author{Mengdi Yin}
\affiliation{National Laboratory of Solid State Microstructures and School of Physics, Nanjing University, Nanjing 210093, China}
\affiliation{State Key Laboratory of Spintronics, Nanjing University, Suzhou 215163, China}

\author{Ronghua Liu}
\email[Contact author: ]{rhliu@nju.edu.cn}
\affiliation{National Laboratory of Solid State Microstructures and School of Physics, Nanjing University, Nanjing 210093, China}
\affiliation{State Key Laboratory of Spintronics, Nanjing University, Suzhou 215163, China}

\begin{abstract}
A pinned chiral soliton lattice reflects magnons and supports collective displacements of its kinks. We show how the force exerted by the reflected magnons destabilizes a phason and sets the spacing of a frequency comb. In a coupled-mode theory, a displacement scatters the pump into sidebands whose propagation gives the radiation force a retarded component. An independent Floquet analysis of the micromagnetic dynamics shows that replacing the sideband response by its instantaneous value restores positive damping to the front mode. In the coupled-mode theory, both relaxation of the driven front and overlapping magnon resonances contribute to the delay. For quasiperiodic Landau--Lifshitz--Gilbert motion with zero degree of the magnetization map at each cell, we derive an exact spectral balance between net Stokes transfer and dissipation in the slow motion. This balance counts sidebands absorbed inside the lattice as well as those that reach a lead. The same scattering vertex weakens at finite displacement and limits the amplitude in the reduced theory. The termination selects among standing phasons in short lattices, while a distinct branch emits a damped phason wave in long lattices. Its comb spacing consequently departs from the inverse-length scaling of a standing mode.
\end{abstract}
\maketitle
\raggedbottom

\section{Introduction}

A wave incident on a deformable reflector can do work on its motion. In cavity optomechanics, the time required for the stored field to adjust to a displacement sets the sign of the radiation-pressure damping \cite{ref2}. Propagating magnons also exert forces on magnetic textures \cite{ref3,ref4,ref5,ref6,ref7}. Scattering from a domain wall can give its friction force a memory \cite{kimMemory}, and a wall can couple dispersively to cavity magnons \cite{trifCavity}. Coupling to skyrmion or vortex modes can produce coherent sidebands \cite{ref8,ref9,ref10,ref11}, as can spin-wave mixing \cite{refHula}, curvature-bound modes \cite{refZhao}, and magnetomechanical motion \cite{refXu}. In a sliding spiral, resonant helimagnon decay excites a phason whose frequency sets the comb spacing \cite{refLiu}. Bragg reflection offers a route to phason excitation in a pinned texture. Even with the pump inside a gap, the incident wave transfers momentum to the texture, and a displacement changes the phase of the reflected wave.

A chiral soliton lattice (CSL) is a deformable magnon Bragg reflector. In a transverse magnetic field, a monoaxial helix forms a periodic array of \(2\pi\) kinks \cite{ref12,ref13,ref14,ref15}. Its periodicity opens magnon gaps \cite{ref16}, and displacements of its kinks support phason standing waves \cite{ref17,ref18,ref19}. The lattice can also slide under suitable driving conditions \cite{ref20,ref21,refLiu}, and its displacement can couple to a cavity photon field \cite{refProskurin}. Here an incident spin wave deforms the source end of a lattice pinned between two leads. A collective oscillation about that deformed state modulates the reflected wave and produces a frequency comb, as observed in the simulations of our companion paper \cite{ref1}.

We construct a theory of the force that sustains this oscillation. A displacement changes the phase of the Bragg scattering amplitude. The scattered magnons propagate through the strained front before exerting a force on the kinks. Eliminating the magnon amplitudes gives a frequency-dependent force kernel, the phason self-energy. Its frequency dependence can be removed at fixed pumped state to test whether the delay is necessary for instability. A second decomposition resolves work into Stokes and anti-Stokes contributions, as in radiation-pressure amplification and cooling \cite{ref23,ref24,ref25,ref26,ref27,ref28}. This distinction matters in a one-sided scattering geometry, where even an instantaneous force can do work on a cycle involving several kinks.

Beyond onset, a line-resolved energy identity derived from the Gilbert equation relates power transferred by the sidebands to dissipation throughout the device. In the coupled-mode theory, the displacement dependence of the Bragg coupling limits the steady oscillation amplitude. Following the phason branches as the termination, length, and damping vary identifies the mode that sets the comb spacing. Numerical protocols, calibration data, and additional controls are given in the Supplemental Material (SM) \cite{refSM}.

\section{Magnetic lattice and coupled dynamics}

\subsection{Micromagnetic model and linear excitations}

\begin{figure}[tbp]
\centering
\includegraphics[width=\linewidth]{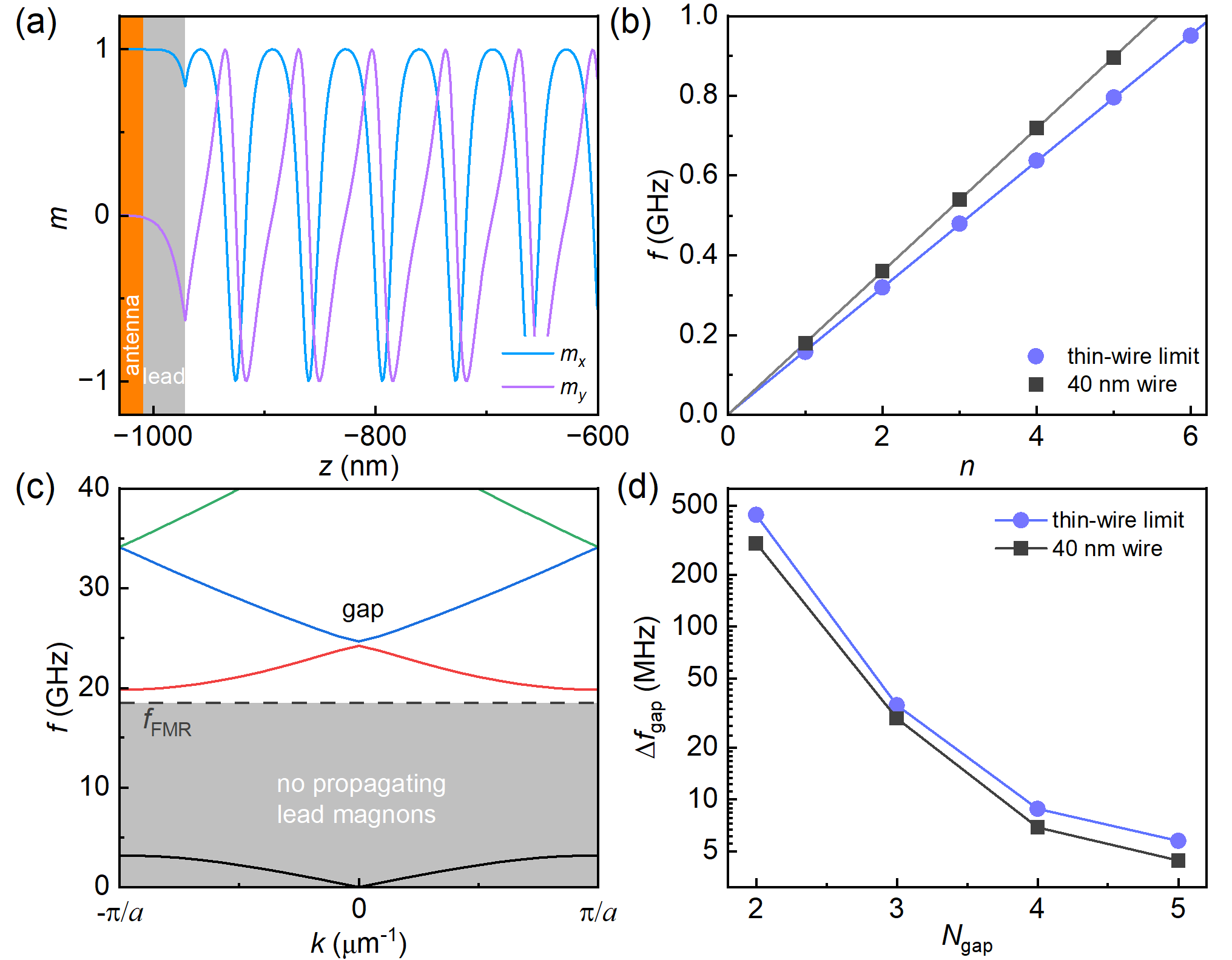}
\caption{Elastic and magnonic excitations of the pinned lattice. (a) Equilibrium in-plane magnetization near the source end. The antenna and lead are marked. (b) Lowest phason frequencies of the finite segment with and without wire magnetostatics. (c) Bloch bands of the periodic thin-wire model. The dashed line marks the ferromagnetic resonance of the leads, \(f_{\rm FMR}\). The shaded frequencies lie below the propagating lead band. (d) Magnon gap widths versus Bragg order. The pump at 24.67 GHz lies in the second-order gap of the 40-nm wire.}
\label{fig:1}
\end{figure}

We take the helix axis as \(z\) and describe the unit magnetization by the energy density
\begin{equation}
\begin{aligned}
\varepsilon={}&A(\partial_z\mathbf m)^2
-D\hat{\mathbf z}\cdot(\mathbf m\times\partial_z\mathbf m)\\
&+K_u m_z^2-M_sBm_x+\varepsilon_{\rm d}.
\end{aligned}
\end{equation}
Here \(A\) is the exchange stiffness, \(D\) is the monoaxial Dzyaloshinskii--Moriya coupling, \(K_u>0\) is a hard-axis anisotropy, and \(\varepsilon_{\rm d}\) is the magnetostatic energy density. We use parameters for CrNb\(_3\)S\(_6\), \(A=1.42\) pJ/m, \(D=0.369\) mJ/m\(^2\), \(M_s=129\) kA/m, and \(K_u=124\) kJ/m\(^3\) \cite{ref38}. The reference transverse field \(B=0.204\) T is \(0.89\) of the nominal critical field \(B_c=0.229\) T. A \(1.944\)-\(\mu\)m segment of a \(40\times40\) nm\(^2\) wire then contains 29 kinks with interior spacing \(a\simeq66.2\) nm [Fig.~\ref{fig:1}(a)]. The leads have \(D=0\) and end in absorbers. A 24-nm antenna in the left lead applies \(b\sin(2\pi f_{\mathrm p} t)\hat{\mathbf z}\). Here \(b\) is the peak microwave field at the antenna.

The dynamics obey
\begin{equation}
\dot{\mathbf m}_i=-\gamma\mathbf m_i\times\mathbf B_{{\rm eff},i}
+\alpha_i\mathbf m_i\times\dot{\mathbf m}_i,
\end{equation}
with gyromagnetic ratio \(\gamma=1.7595\times10^{11}\ {\rm rad\,s^{-1}\,T^{-1}}\) and local Gilbert damping \(\alpha_i\). The reference calculation resolves the wire along \(z\) in 1.5-nm cells and treats each square cross section as uniformly magnetized. It uses the MuMax3 interaction stencils \cite{ref39} and the full magnetostatic kernel of the resulting chain of prisms \cite{ref40}. We also consider a thin-wire model with magnetostatics omitted. Independent MuMax3 simulations on matched meshes reproduce the linear spectrum, and a calculation that resolves the cross section reproduces the instability and its comb spacing.

The pump detuning from the gap edge matters for comparing longitudinal meshes. Reducing the cell length from 1.5 to 0.75 nm lowers the gap by about 60 MHz, comparable to the reference detuning. At a fixed pump frequency the comb almost disappears. When the pump is retuned with the gap, the instability persists and its phason frequency agrees within \(5\%\). The lower threshold shifts by 9 mT and the summed mean-square kink displacement can increase by \(75\%\). Thus the onset frequency is better determined than the saturated amplitude. Section S2 and Fig.~S2 of the SM give the mesh-dependent windows, rates, and amplitudes.

The two excitations coupled by the pump appear in different parts of the spectrum [Figs.~\ref{fig:1}(b)--\ref{fig:1}(d)]. At low frequency the finite lattice supports standing phasons. At the Bragg wave number \(G=2\pi/a\), the second-order magnon gap lies wholly within the propagating band of the leads. In the wire its edges are near 24.62 and 24.93 GHz, so that a 24.67-GHz wave reaches the lattice through the lead and encounters a gap. Keeping the Bloch components \(e^{\pm iGz}\) and writing \(q=k-G\) gives
\begin{equation}
\omega_\pm(q)=\omega_c+\beta q^2\pm\sqrt{\kappa^2+v^2q^2},
\end{equation}
where \(\beta\) describes the curvature common to both branches. The splitting fixes \(\kappa=\pi\Delta f_{\rm gap}=0.954\) ns\(^{-1}\). A fit to a 25-kink ring gives \(v=1053\) m/s for the coupled-mode theory (CMT). The second parameter controlling magnon propagation is the amplitude decay rate \(\eta\). For out-of-plane and in-plane stiffnesses \(h_1\) and \(h_2\), the leading Gilbert contribution is
\begin{equation}
\eta=\alpha\omega\,\frac{\epsilon+\epsilon^{-1}}{2},\qquad \epsilon=\sqrt{h_1/h_2},
\end{equation}
where \(\epsilon\) is the ratio of the in-plane to the out-of-plane precession amplitude for this two-stiffness mode. The gap-mode decay rate \(\eta/\alpha=249.5\) ns\(^{-1}\) corresponds to an effective ellipticity of 2.85. We use amplitude decay rates throughout, with \(f\) in cycles per unit time and \(\omega\) or \(\Omega\) in radians per unit time. The 29-kink wire has 29 kink-displacement modes. The lowest modes have profiles close to \(\sin(n\pi j/30)\) at kink \(j\) and nearly harmonic undamped frequencies, starting at 0.181 and 0.362 GHz. Their spacing gives an elastic wave speed \(c\simeq720\) m/s through \(f_n\simeq nc/(2L)\), where \(L=(N_{\rm kink}+1)a\) includes the two end intervals of the clamped chain.

A phason acquires inertia because an in-plane translation induces an out-of-plane tilt. For a slow translation \(X\) of a periodic cell with equilibrium angle \(\phi(z)\), the tilt is \(\theta=-(M_s/\gamma)\dot XH_\theta^{-1}\phi'\), where \(H_\theta\) is the out-of-plane Hessian. Eliminating the tilt from the undamped quadratic Lagrangian gives the kinetic term. The corresponding Gilbert dissipation fixes the amplitude decay rate. Per kink and per unit cross-sectional area, the mass \(M\) and the associated rate \(\Gamma_0\) satisfy
\begin{equation}
\begin{aligned}
M&=\left(\frac{M_s}{\gamma}\right)^2
\int_{\rm cell}\phi'H_\theta^{-1}\phi'\,dz,\\
\Gamma_0&=\alpha\frac{\gamma}{2M_s}
\frac{\int_{\rm cell}(\phi')^2dz}
{\int_{\rm cell}\phi'H_\theta^{-1}\phi'\,dz}.
\end{aligned}
\end{equation}

The low-order phasons have nearly the same intrinsic damping because each kink moves with essentially the same local translation profile. In the rigid-kink approximation the mass and viscous matrices are proportional, with ratio \(2\Gamma_0\). The full low-frequency dynamics gives \(\Gamma_0/\alpha\simeq196.6\) ns\(^{-1}\), or \(\Gamma_0\simeq0.49\) ns\(^{-1}\) at \(\alpha=0.0025\) (SM, Sec.~S1). Differences in the driven damping of these modes must therefore come primarily from their coupling to the magnons.

\subsection{Magnon radiation pressure and the pumped state}

Near the gap, the counterpropagating magnon components have envelopes \(\psi_\pm\) in the frame rotating at \(\omega_{\mathrm p}\). A displacement \(u(z,t)\) changes the phase of the Bragg Fourier component \cite{ref43}, giving
\begin{equation}
\begin{aligned}
i(\partial_t\pm v\partial_z)\psi_\pm={}&(\Delta-i\eta)\psi_\pm
+\kappa e^{\mp2iGu}\psi_\mp\\
&+(\sigma_s|\psi_\pm|^2+\sigma_x|\psi_\mp|^2)\psi_\pm.
\end{aligned}
\end{equation}
The detuning is \(\Delta=2\pi(f_c-f_{\mathrm p})\), with \(f_c=\omega_c/(2\pi)\), and \(|\psi_\pm|^2\) is an energy density. The self- and cross-Kerr coefficients \(\sigma_s\) and \(\sigma_x\) follow from the nonlinear Bloch-wave frequency shifts of a periodic ring. The factor \(e^{\mp2iGu}\) follows from translation of the grating through \(u\) in a scattering event with momentum transfer \(2\hbar G\). The effects of strain and velocity on the pump separate under the transformation \(\tilde\psi_\pm=\psi_\pm e^{\pm iGu}\). In this representation,
\begin{equation}
\begin{aligned}
i(\partial_t\pm v\partial_z)\tilde\psi_\pm={}&(\Delta-vG\partial_zu\mp G\partial_tu-i\eta)\tilde\psi_\pm+\kappa\tilde\psi_\mp\\
&+(\sigma_s|\tilde\psi_\pm|^2+\sigma_x|\tilde\psi_\mp|^2)\tilde\psi_\pm .
\end{aligned}
\end{equation}
The strain term \(-vG\partial_z u\) lowers the local Bragg frequency in a stretched region. The velocity terms \(\mp G\partial_t u\) give the two components opposite Doppler shifts. Both effects enter through the same scattering amplitude. Its rotating-frame energy density is \((\kappa/\omega_{\mathrm p})(X+X^*)\), with \(X=e^{-2iGu}\psi_+^*\psi_-\). Taking its negative displacement derivative gives the force per unit volume,
\begin{equation}
f(z,t)=-\frac{4G\kappa}{\omega_{\mathrm p}}
\operatorname{Im}\!\left(e^{-2iGu}\psi_+^*\psi_-\right).
\end{equation}

This force also follows from momentum balance. Each conversion of a backward magnon into a forward magnon removes \(2\hbar G\) from the lattice. With magnon momentum density \(p=(G/\omega_{\mathrm p})(|\psi_+|^2-|\psi_-|^2)\) and flux \(\Pi=(Gv/\omega_{\mathrm p})(|\psi_+|^2+|\psi_-|^2)\), the balance is \(\partial_t p+\partial_z\Pi=-f-2\eta p\). Integration retains the momentum flux through both ports. Projecting the force onto the kink coordinates gives
\begin{equation}
\begin{aligned}
M(\ddot u_j+2\Gamma_0\dot u_j)={}&k_s(u_{j+1}-2u_j+u_{j-1})\\
&+\int w_j(z)f(z,t)\,dz,
\end{aligned}
\end{equation}
where \(k_s\) is the spring stiffness and \(w_j(z)\) interpolates the displacement of kink \(j\). We impose \(\psi_+(0)=\sqrt{j_{\rm in}/v}\) and \(\psi_-(L)=0\), where \(j_{\rm in}\) is the incident power per unit area. The calculations shown use the original rounded spring input calibrated to the weakly damped fundamental, which gives \(c=709\) m/s. Calibration to the undamped frequency increases the stiffness by \(2.7\%\) and shifts the calculated window edges by 1--4 mT (SM, Sec.~S1). All parameters of this reduced model are determined independently of the driven instability.

The wave first establishes a statically deformed scattering state [Figs.~S1(a) and S1(b)]. The incident momentum stretches the front of the lattice and compresses the interior against its termination. In the stretched region the local detuning changes by \(-vG\partial_z u_0\). At \(b=0.24\) T this shift has magnitude about \(3.0\) ns\(^{-1}\) over the first ten kinks, large enough to move the pump out of the local gap and into the upper magnon band. The pump can then penetrate the very region that exerts the largest force. Strain and Kerr shifts thus enter the detuning of the pumped grating. In the reference 40-nm CMT, removing the Kerr terms leaves the front mode damped over the tested range \(0.24\le b\le0.30\) T. A different mode grows at higher drive (SM, Sec.~S3).

A weak reflected carrier at the port can coexist with a substantial force. Integrating the stationary magnon balance over the lattice gives
\begin{equation}
F=\frac{2G}{\omega_{\mathrm p}}\left(j_{\rm in}-j_T-d_+\right)=\frac{2G}{\omega_{\mathrm p}}\left(j_R+d_-\right),
\end{equation}
where \(j_R\) and \(j_T\) are reflected and transmitted power per area and \(d_\pm=2\eta\int|\psi_\pm|^2dz\) are losses in the two components. A magnon transfers momentum on Bragg reflection even if it is absorbed on the way back. At 0.24 T the returning magnons that are absorbed account for about \(70\%\) of the force in the CMT. The reflected wave measured in the lead samples only those that escape.

On increasing the incident drive, the pumped configuration becomes unstable. On the 1.5-nm mesh of the reference micromagnetic chain at \(f_{\mathrm p}=24.67\) GHz and \(\alpha=0.0025\), the front mode grows between \(b_{H1}=0.2253\) T and \(b_{H2}=0.2526\) T. Across this window its frequency falls from 0.389 to 0.330 GHz and tracks the spacing of the saturated comb to within \(0.6\%\). Continuous growth of the squared displacement at the lower boundary and the absence of resolved hysteresis support a supercritical secondary Hopf (Neimark--Sacker) bifurcation \cite{ref42,ref1}. Linearization about the pumped state separates the static magnon force from the delayed force that drives the growing mode.

\section{Retarded backaction and energy transfer}

\subsection{Self-energy and the causal stability test}

We linearize about the pumped state \((\psi_0,u_0)\). The variation of \(e^{\mp2iGu}\) supplies a vertex proportional to \(\mp2iG\kappa e^{\mp2iGu_0}\psi_{\mp0}\,\delta u\). It scatters a pump magnon into a Stokes sideband at \(\omega_{\mathrm p}-\Omega\) or an anti-Stokes sideband at \(\omega_{\mathrm p}+\Omega\). The sign of the work depends on the phase of the returning force relative to the kink velocity, which requires the propagation of these sidebands. Since the Kerr terms mix complex amplitudes and their conjugates, we retain the four components \(\mu=(\delta\psi_+,\delta\psi_-,\delta\psi_+^*,\delta\psi_-^*)\). The resulting equations have the block form
\begin{equation}
\begin{aligned}
\dot\mu&=\mathbf{L}\mu+\mathbf{V}\delta u,\\
M(\delta\ddot u+2\Gamma_0\delta\dot u)&=-(\mathbf{K}-\mathbf{K}_c)\delta u+\mathbf{F}\mu .
\end{aligned}
\end{equation}
Here \(\mathbf L\) is the open magnon generator at fixed pumped texture, \(\mathbf V\) scatters the pump from a displacement, and \(\mathbf F\) converts the sideband field back into force. The elastic stiffness is \(\mathbf K\). The contact stiffness \(\mathbf K_c\) comes from differentiating the grating phase in the force at fixed magnon amplitudes. For a mode proportional to \(e^{\lambda t}\), elimination of \(\mu\) gives
\begin{equation}
\begin{aligned}
&\left[M(\lambda^2+2\Gamma_0\lambda)+\mathbf{K}-\mathbf{K}_c\right]\delta u=\bm{\Sigma}_F(\lambda)\,\delta u,\\
&\bm{\Sigma}_F(\lambda)=\mathbf{F}(\lambda-\mathbf{L})^{-1}\mathbf{V} .
\end{aligned}
\end{equation}
Away from a pole of the frozen magnon operator, this Schur complement is exact for the linearized CMT. The three factors in \(\bm{\Sigma}_F\) describe scattering by the phason, propagation of the sidebands, and their force on the lattice. With \(\lambda=-\Gamma+i\Omega\), a negative \(\Gamma\) means growth. The static control replaces \(\bm{\Sigma}_F(\lambda)\) by \(\bm{\Sigma}_F(0)\) and retains the same pumped state and contact stiffness. This substitution removes the frequency dependence of the sideband response. We implement the same elimination on the numerical time-step map, where the instantaneous limit of the resolvent is obtained at unit multiplier (SM, Sec.~S1).

The micromagnetic equations allow an independent test. Linearizing the Gilbert equation about the pump-periodic orbit gives \(\delta\dot{\mathbf m}=L(t)\delta\mathbf m\). Expansion in harmonics of the pump yields a Floquet--Hill matrix \cite{ref45,ref46}. In the periodic local tangent basis (SM, Sec.~S1~G), we retain the zero-harmonic component \(\mathbf c_0\) and eliminate the nonzero harmonic sectors \(Q\), obtaining
\begin{equation}
\begin{aligned}
\lambda\mathbf c_0&=[A_0+\bm{\Sigma}_H(\lambda)]\mathbf c_0,\\
\bm{\Sigma}_H(\lambda)&=H_{0Q}(\lambda I-H_{QQ})^{-1}H_{Q0}.
\end{aligned}
\end{equation}

The elimination is exact within the retained harmonic space. The retained coordinates are magnetization perturbations, and the eliminated coordinates are their pump sidebands. No identification of these sectors with the CMT normal modes is required. At the same orbit, \(A_0\), \(A_0+\bm{\Sigma}_H(0)\), and \(A_0+\bm{\Sigma}_H(\lambda)\) give the pump-averaged, instantaneous-sideband, and full problems, respectively. We check the full damping against direct integration over one pump period (SM, Sec.~S3).

\begin{figure}[tbp]
\centering
\includegraphics[width=\columnwidth]{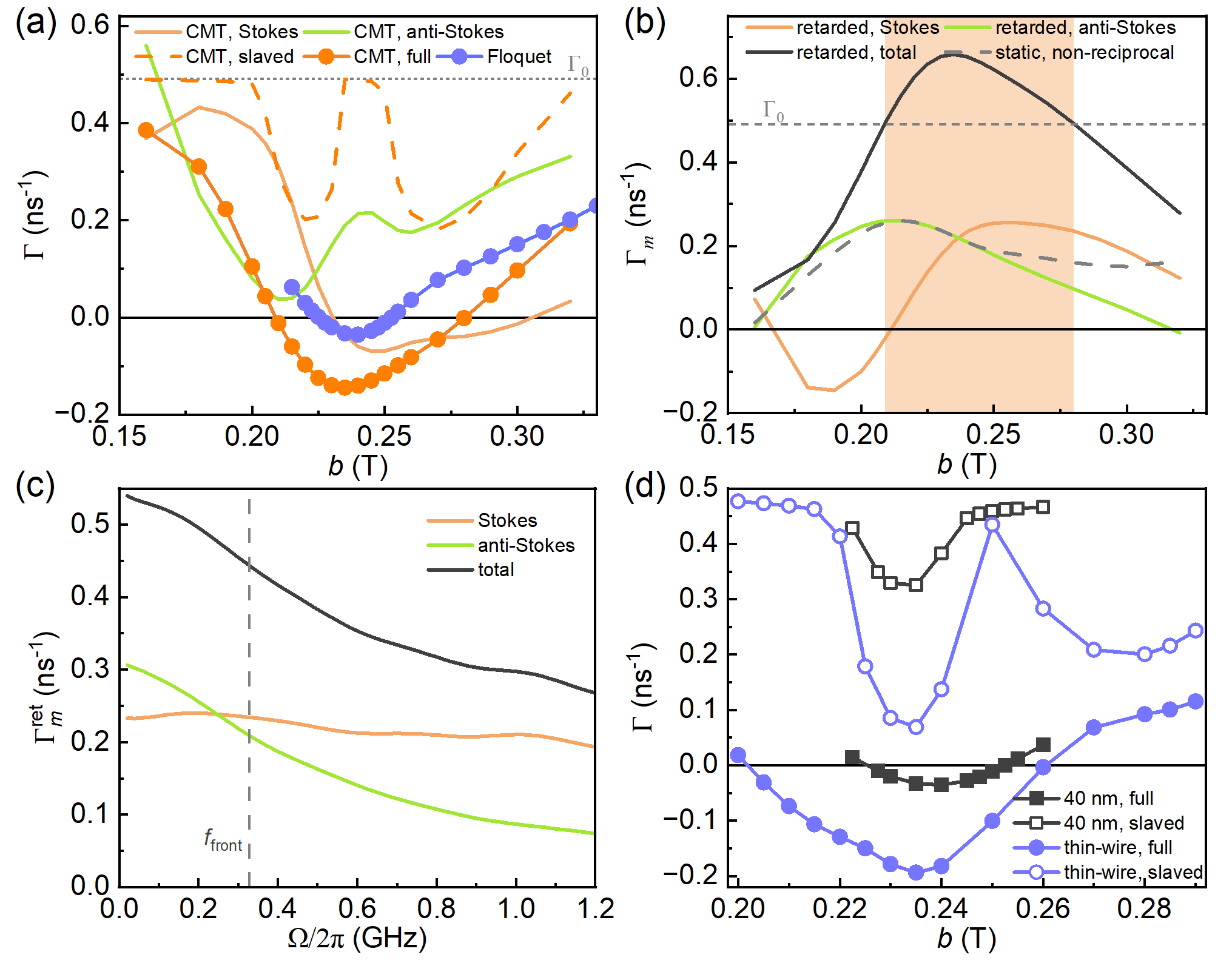}
\caption{Retarded backaction on the front phason mode at \(\alpha=0.0025\). (a) Net damping from the full CMT, the instantaneous (slaved) and single-channel controls, and the micromagnetic chain. (b) Projected gain on the full CMT mode. The black curve gives the total projected gain from the dashed static contribution and both retarded sideband contributions. (c) Retarded gain versus evaluation frequency at fixed mode profile. The vertical dashed line marks the oscillation frequency \(f_{\rm front}\) of the pumped front mode. (a)--(c) refer to the 40-nm wire. (d) Micromagnetic Floquet--Hill damping with full (filled) and instantaneous (open) sideband response. Circles denote the thin-wire model at \(f_{\mathrm p}=24.2313\) GHz and squares the 40-nm wire at 24.67 GHz. Negative \(\Gamma\) denotes growth. Lines in (d) guide the eye. The full, instantaneous, and chain curves in (a) and three wire drives in (d) also appear in Figs.~3(b) and 3(a), respectively, of Ref.~\cite{ref1}.}
\label{fig:2}
\end{figure}

Figure~\ref{fig:2}(d) shows the sign test at \(\alpha=0.0025\). The full response makes the front mode unstable in both geometries at their respective pump frequencies. Substituting the instantaneous response restores positive damping at the sampled unstable drives. For example, in the 40-nm wire at \(b=0.24\) T, \(\Gamma\) changes from \(-0.035\) to \(+0.38\) ns\(^{-1}\). The static force already reduces the damping below the bare value of \(0.49\) ns\(^{-1}\), but the sideband delay is required to overcome the remaining loss. At the same drive and damping, a 0.75-nm mesh with \(f_{\mathrm p}=24.610\) GHz gives \(-0.0487\) and \(+0.446\) ns\(^{-1}\), respectively. The zero-harmonic profiles have overlap 0.943, identifying the same front branch in the two controls (SM, Sec.~S3).

For a single mode, the force kernel makes the roles of the in-phase and quadrature forces explicit. Absorb the contact stiffness into a reference frequency \(\Omega_0\), and write \(M(\lambda^2+2\Gamma_0\lambda+\Omega_0^2)=\Sigma_F(\lambda)\). Its imaginary and real parts give
\begin{equation}
\begin{aligned}
\Gamma &= \Gamma_0-\frac{\operatorname{Im}\Sigma_F(\lambda)}{2M\Omega},\\
\Omega^2 &= \Omega_0^2-\frac{\operatorname{Re}\Sigma_F(\lambda)}{M}
             +\Gamma(\Gamma-2\Gamma_0).
\end{aligned}
\label{eq:scalar}
\end{equation}
For weak damping and a smoothly varying kernel one can evaluate \(\Sigma_F\) at \(i\Omega\) and neglect the last, second-order term in the frequency shift. The quadrature force then supplies the gain, and the in-phase force shifts the frequency. When modes mix we solve the matrix problem and define the eigenvalue gain by \(\Gamma_m=\Gamma_0-\Gamma\).

\subsection{Retardation, nonreciprocity, and scattering channels}

One-sided pumping breaks reciprocity of the force between two kinks, allowing even the static response to change the damping of a collective mode. We write \(\bm{\Sigma}_F(0)=\mathbf S+\mathbf A\) as the sum of real symmetric and antisymmetric parts, and define \(\bm{\Sigma}_{\rm ret}(\lambda)=\bm{\Sigma}_F(\lambda)-\bm{\Sigma}_F(0)\). For a complex displacement profile \(e\),
\begin{equation}
{\rm Im}(e^\dagger\mathbf{S}e)=0,\qquad {\rm Im}(e^\dagger\mathbf{A}e)=\sum_{ij}A_{ij}\,{\rm Im}(e_i^*e_j).
\end{equation}
Kinks moving in phase therefore extract no work from the static force. Relative phases allow the antisymmetric part to do work around a cycle \cite{ref47,ref48}. It can even destabilize a nearly degenerate pair at other parameters (SM, Sec.~S1). The role of delay in the reference wire is established by the sign change in Fig.~\ref{fig:2}(d).

Projection onto the full mode resolves the work of each force component at a fixed displacement profile. For prescribed motion \(u(t)=\operatorname{Re}(e\,e^{i\Omega t})\) and the periodic force at that frequency, the work per cycle and its amplitude-rate estimate are
\begin{equation}
\begin{aligned}
W &= \pi\operatorname{Im}(e^\dagger\bm{\Sigma}_F e),\\
\Gamma_{\rm work} &\equiv \frac{W}{2T E_{\rm osc}}
  =\frac{\operatorname{Im}(e^\dagger\bm{\Sigma}_F e)}
         {2M\Omega\,e^\dagger e},
\end{aligned}
\label{eq:work}
\end{equation}
with \(T=2\pi/\Omega\) and the harmonic normalization \(E_{\rm osc}=M\Omega^2e^\dagger e/2\). Converting work to a rate in this way assumes equal mean kinetic and potential energies. A split of the force gives an additive split of the work on the specified motion. Recomputing an eigenvalue with one force removed also changes the motion.

In the time-step map at \(b=0.24\) T, the static and retarded forces contribute \(+0.209\) and \(+0.444\) ns\(^{-1}\), respectively, to this projected rate [Fig.~\ref{fig:2}(b)]. Resolving the same force by outgoing frequency instead gives \(+0.729\) ns\(^{-1}\) from Stokes scattering and \(-0.076\) ns\(^{-1}\) from anti-Stokes scattering. With our \(e^{+i\Omega t}\) convention for a perturbation in the pump frame, the force readout on \(\delta\psi\) picks out \(\omega_{\mathrm p}-\Omega\), and that on \(\delta\psi^*\) picks out \(\omega_{\mathrm p}+\Omega\). The two sectors mix through the Kerr terms during propagation. Both sums give \(0.653\) ns\(^{-1}\), close to the eigenvalue gain of \(0.632\) ns\(^{-1}\). The delay accounts for most of the positive work, while the Stokes excess identifies the source of that work. The fixed-profile spatial response calculation in the SM separates force magnitude from phase (Fig.~S3). At the front-mode frequency, the larger quadrature fraction of the Stokes force accounts for most of the difference in work between the channels. Both channel responses there include the zero-frequency force. The frequency scan in Fig.~\ref{fig:2}(c) isolates the contribution from retardation.

A weak-probe calculation in the CMT measures how long magnons remain in the pumped front while the kink positions are held fixed. The energy stored over the first seven kinks divided by the incident probe power gives a dwell time of 0.49--0.56 ns near the first sidebands, comparable to \(1/\Omega\). A separate calculation with homogeneous incoming boundary conditions resolves the poles of the frozen-front response. A nonoscillating relaxation pole contributes \(56\%\) of the projected retarded gain at 0.24 T. The oscillating resonances overlap, and none contributes more than \(11\%\) individually. Thus both adjustment of the magnon population and propagation through the deformed front enter the force. A gain spread over these time scales varies smoothly across the observed phason frequencies [Fig.~\ref{fig:2}(c)].

For a scalar delayed restoring force \(F_{\rm ret}(t)=-\int_0^\infty K(s)u(t-s)\,ds\), the quadrature force is proportional to \(\int K(s)\sin(\Omega s)\,ds\). In the short-memory limit this gives
\begin{equation}
\Gamma_m^{\rm ret}=\frac{{\rm Im}\Sigma_{\rm ret}(i\Omega)}{2M\Omega}\simeq\frac{1}{2M}\int_0^\infty tK(t)\,dt.
\end{equation}
The first moment of the kernel then acts as a negative friction \cite{ref53}. At the operating frequency \(\Omega\tau\) is of order unity, so we use the full response in calculating the gain. The short-memory expression explains how a restoring force with a delay can supply work across a band of frequencies.

Resonant three-magnon models also contain a pump, a low-frequency oscillator, and sidebands \cite{ref8,refZhao,refLiu}. For two discrete sideband modes with equal couplings and decay rates \(\gamma_\pm=\alpha(\omega_{\mathrm p}\pm\Omega)\) on resonance, the anti-Stokes channel cancels a fraction \(\gamma_-/\gamma_+\) of the Stokes gain. For the parameters of Refs.~\cite{ref8,refZhao} this fraction is about 0.8--0.9. At the pushed CSL front, the open scattering response weights the two channels differently, and the cancellation is only 10--18\% for the linear CMT mode across the sampled window. These fractions depend on coupling and detuning. The evidence for the mechanism here comes from the sign change when memory is removed and from the spatial and spectral response of the front. The CMT overestimates the maximum magnon gain in the reference wire by about \(20\%\). Because gain and intrinsic damping nearly cancel, its instability window is about 2.6 times wider than in the chain. We therefore use the micromagnetic calculation for quantitative thresholds and the CMT to resolve the forces acting on the mode.

\subsection{Exact energy balance in the open system}

The self-energy describes the onset of motion. For the saturated state one can determine the power sustaining the oscillation directly from the magnetization, without assigning forces to kink coordinates. Write the quasiperiodic magnetization as \(\mathbf m_i(t)=\mathbf n_i(\omega_{\mathrm p} t,\omega_r t)\), with incommensurate frequencies and \(\omega_r=2\pi f_{\rm rep}\). The complex Fourier coefficients obey \(\mathbf c_{i,-m,-n}=\mathbf c_{i,mn}^*\). Counting each conjugate pair once, the Gilbert power in one physical line is
\begin{equation}
D_{mn}=\frac{2M_s}{\gamma}\sum_i\alpha_i\Delta V\,
(m\omega_{\mathrm p}+n\omega_r)^2|\mathbf c_{i,mn}|^2.
\end{equation}
Here \(\Delta V\) is a cell volume, and the sum includes the lattice, leads, and absorbers. The slow harmonics \(m=0\) together dissipate power \(P_{\rm ph}\). If the map \(\mathbf n_i\) from the two phases to the unit sphere has zero degree at every cell, the Gilbert equation gives two identities,
\begin{equation}
\begin{aligned}
\sum_{f_{mn}>0}\frac{nD_{mn}}{f_{mn}}&=0,\\
\sum_{f_{mn}>0}\frac{mD_{mn}}{f_{mn}}&=\frac{P_{\rm pump}}{f_{\mathrm p}},
\qquad f_{mn}=mf_{\mathrm p}+nf_{\rm rep}.
\end{aligned}
\end{equation}
Here \(P_{\rm pump}\) is the time-averaged work per unit time of the applied antenna field. The first identity states that the slow motion is sustained by the excess of down-converted over up-converted power, weighted by the change in frequency. Isolating the slow terms gives
\begin{equation}
P_{\rm ph}=f_{\rm rep}\sum_{m\geq1,n}
\frac{-nD_{mn}}{mf_{\mathrm p}+nf_{\rm rep}}.
\end{equation}
Each remaining pair is indexed by \(m\geq1\), with the signed denominator retained. Summing power over sidebands without this weight would miss the differing numbers of phason-frequency quanta transferred at different orders. When the first sideband pair dominates, the relation reduces to \(P_{\rm ph}\simeq(\omega_r/\omega_{\mathrm p})(D_{1,-1}-D_{1,1})\) for \(\omega_r\ll\omega_{\mathrm p}\). The appendix derives these dissipative analogs of the Manley--Rowe relations \cite{ref49,ref50,ref51,ref52}. They hold at finite amplitude on a smooth two-frequency torus satisfying the degree condition. Across seven micromagnetic comb states the numerical balances close to within \(0.2\%\). Stokes lines supply 2.4--2.9 times the slow-mode dissipation, while anti-Stokes lines remove 1.4--1.9 times that dissipation. Their difference sustains the oscillation. Thus a sizable anti-Stokes loss at saturation is consistent with the much weaker anti-Stokes contribution projected on the linear CMT mode. The measurements refer to different states and different observables.

\begin{figure}[tbp]
\centering
\includegraphics[width=\columnwidth]{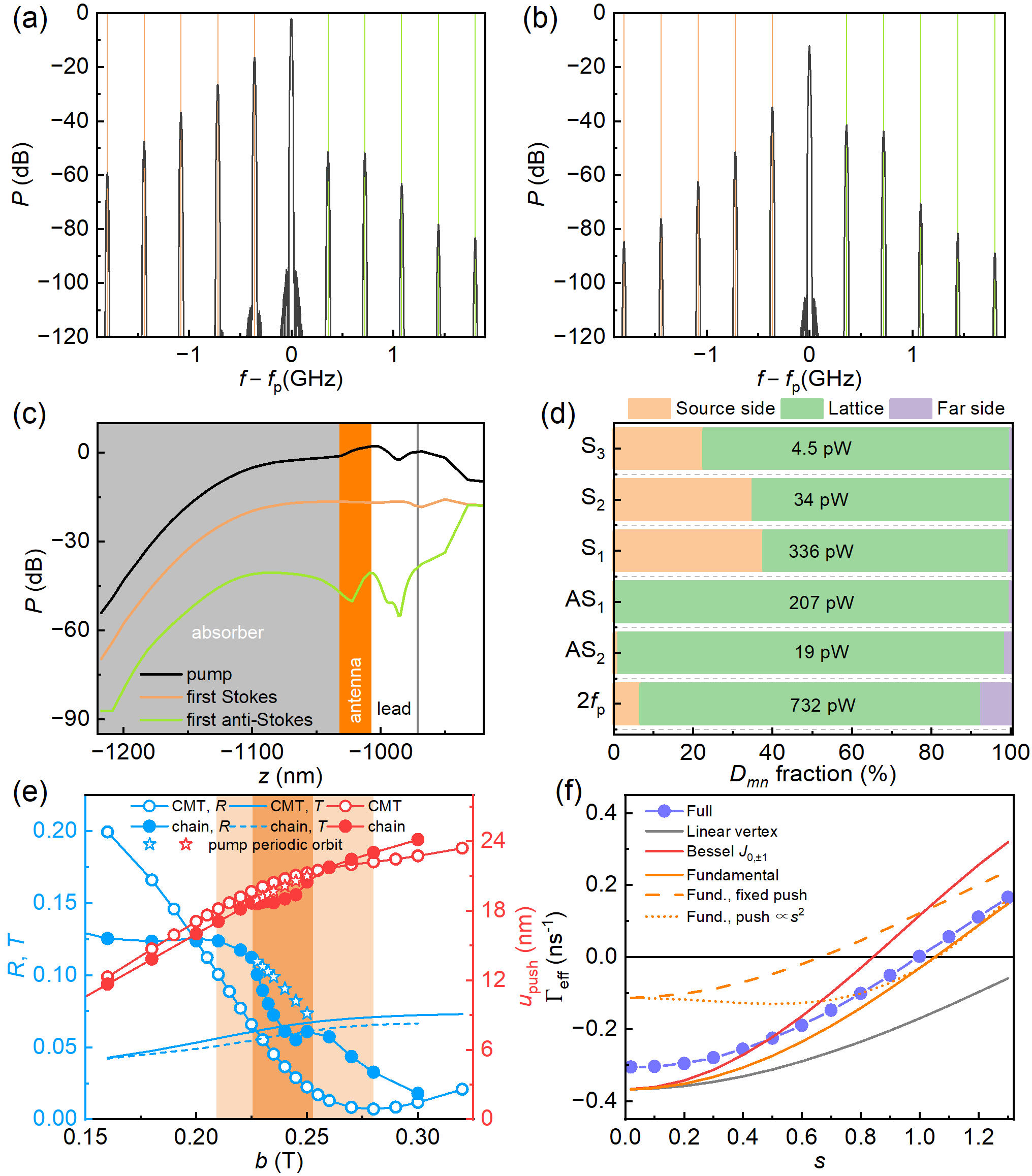}
\caption{Energy flow and carrier depletion in the 40-nm wire at \(\alpha=0.0025\). (a),(b) Source-side and transmitted spectra relative to the incident carrier (160-ns record). The source-side carrier includes incident and reflected waves. (c) Carrier and first sidebands across the source. (d) Regional shares of each line's Gilbert dissipation. Panels (a)--(d) use \(b=0.24\) T. (e) Carrier reflectance, transmittance, and maximum mean kink displacement versus drive. Open and filled circles denote CMT and chain results, with solid and dashed transmission curves and light and dark shading for their respective instability windows. Stars mark reference-orbit reflectance (blue) and displacement (red). The chain reflectance and displacement also appear in Fig.~3(c) of Ref.~\cite{ref1}. (f) Net damping at \(b=0.24\) T for prescribed CMT motion scaled by \(s\). The curves vary the waveform, orders in the Bragg vertex, and mean displacement. The reference oscillation has \(s=1\).}
\label{fig:3}
\end{figure}

Energy is dissipated throughout the open device [Figs.~\ref{fig:3}(a)--\ref{fig:3}(d)]. At 0.24 T the antenna supplies \(P_{\rm pump}=9.34\) nW, of which only \(P_{\rm in}=5.18\) nW is incident on the lattice. The antenna also emits in the opposite direction, and its loading depends on the reflected field. About two-thirds of the incident power is absorbed at the carrier inside the lattice and one-fifth is converted to other frequencies. For the first Stokes line, \(38\%\) of its total Gilbert dissipation occurs on the source side. For the first anti-Stokes line, \(99\%\) occurs inside the lattice. These percentages locate energy loss after propagation. They cannot be read as reflection coefficients.

The spectral consequence is directly visible at the detector. The first reflected Stokes line is nearly uniform along the clean lead, 16--17 dB below the incident carrier. At the anti-Stokes frequency the signal varies by about 14 dB over just 36 nm. Four-wave mixing of the carrier and Stokes wave in the lead produces an additional anti-Stokes wave that interferes with emission from the lattice. The reflected Stokes comb therefore provides a more reproducible measure of the phason spacing, whereas the internal conversion of energy requires the spatially integrated balance.

\subsection{Imprint of the comb on the carrier}
\label{sec:imprint}

The instability leaves a measurable imprint even at the incident frequency. The appropriate reference is the pump-periodic orbit continued to the same drive by shooting, including the fields where the orbit has become unstable [Fig.~\ref{fig:3}(e)]. Comparing it with the saturated state isolates the effect of phason motion from the change in static deformation that would already occur with increasing drive. At 0.24 T the carrier reflectance falls by 0.030, about a third of its value on the periodic orbit. The maximum mean displacement also decreases. Both deficits follow the summed mean-square oscillation amplitude \(U^2=\sum_j\langle\delta u_j^2\rangle\) as the comb grows and recedes across the window [Fig.~S1(c)]. Matching the pump detuning on a finer mesh changes \(U^2\) substantially but preserves the proportionality (SM, Sec.~S2).

A wave-flux measurement in the clean lead accounts for most of the missing reflected carrier: the reflected Stokes lines carry 66--87\% of the carrier deficit across the window. The change in transmission is below \(0.1\%\) of \(P_{\rm in}\). At the reference drive the outgoing Stokes flux amounts to \(2.3\%\) of \(P_{\rm in}\), compared with a carrier deficit of \(2.9\%\). Regional dissipation and outgoing power therefore give complementary measurements, with different normalizations.

A prescribed-motion test explains the sign of the carrier change. We impose the measured micromagnetic motion on the CMT magnon equations. The time-averaged Bragg factor \(\langle e^{-2iG\delta u}\rangle\) falls to 0.46 at the fifth kink. The resulting loss of coherent carrier scattering accounts for most of the reflectance dip in this calculation. Relaxation of the mean deformation partly compensates it, because a smaller static displacement increases the reflectance. The relative sizes assigned to the two effects depend on the order in which they are introduced, but their opposing signs identify the role of the oscillation.

\subsection{Nonlinear work balance and saturation in the CMT}

In the CMT the oscillation saturates when the magnon work per cycle balances the Gilbert loss. To evaluate the amplitude dependence of this balance, we prescribe \(u_j(t)=\bar u_j+s\,\delta u_j(t)\), where the dimensionless factor \(s\) scales the deviation \(\delta u_j\) from the mean \(\bar u_j\) of a saturated CMT trajectory, and solve for the responding magnon field. Over a full cycle the conservative string force does no net work. The magnon work and intrinsic loss then define an effective amplitude damping
\begin{equation}
\Gamma_{\rm eff}(s)=\Gamma_0-\frac{\langle\sum_jF_j\dot u_j\rangle}{2M\sum_j\langle\dot u_j^2\rangle},
\end{equation}
where \(F_j\) is the force on kink \(j\). A positive slope at a zero of \(\Gamma_{\rm eff}\) gives restoring amplitude feedback along this prescribed motion. For five drives the full calculation recovers the zero at \(s=1.00\pm0.01\) [Fig.~\ref{fig:3}(f)]. Since the waveform and frequency are inputs, this test identifies which forces maintain the measured amplitude.

The displacement dependence of the Bragg phase separates carrier depletion from saturation of the gain. For a fundamental displacement \(\delta u=|A|\cos(\Omega t+\vartheta)\), the Jacobi--Anger expansion gives
\begin{equation}
e^{-2iG\delta u}=\sum_n(-i)^nJ_n(x)\,e^{in(\Omega t+\vartheta)},\qquad x=2G|A|.
\end{equation}
At the front \(x=2G|A|\) reaches 1.0--2.5. The time-averaged carrier coupling acquires a factor \(J_0(x)\), while scattering into the first sidebands is reduced relative to its linear value by \(2J_1(x)/x\). Varying \(J_0\) alone leaves the net damping negative through \(s=1.25\). Applying the first-sideband factor alone brings the net damping through zero near \(s=0.75\)--0.78. Higher scattering orders and harmonics of the motion bring the zero to the self-consistent amplitude. The dominant stabilizing mechanism in the CMT is therefore the weakening of the sideband vertex that supplies the gain.

The mean displacement also relaxes as \(s\) grows. This relaxation increases the magnon gain and offsets part of the stabilization from the moving vertex. The same relaxation that partly restores the reflected carrier can therefore also return power to the phason. At 0.24 T the CMT gives \(U^2\simeq600\) nm\(^2\), compared with about 234 nm\(^2\) in the micromagnetic chain. When the measured chain motion is imposed, the CMT still supplies excess work at the chain amplitude. The controls thus resolve saturation within the CMT, while the microscopic partition of stabilizing forces in the chain remains open.

\section{Frequency pulling and mode selection}

\subsection{Dressed branches of the short lattice}

\begin{figure}[htbp]
\centering
\includegraphics[width=\linewidth]{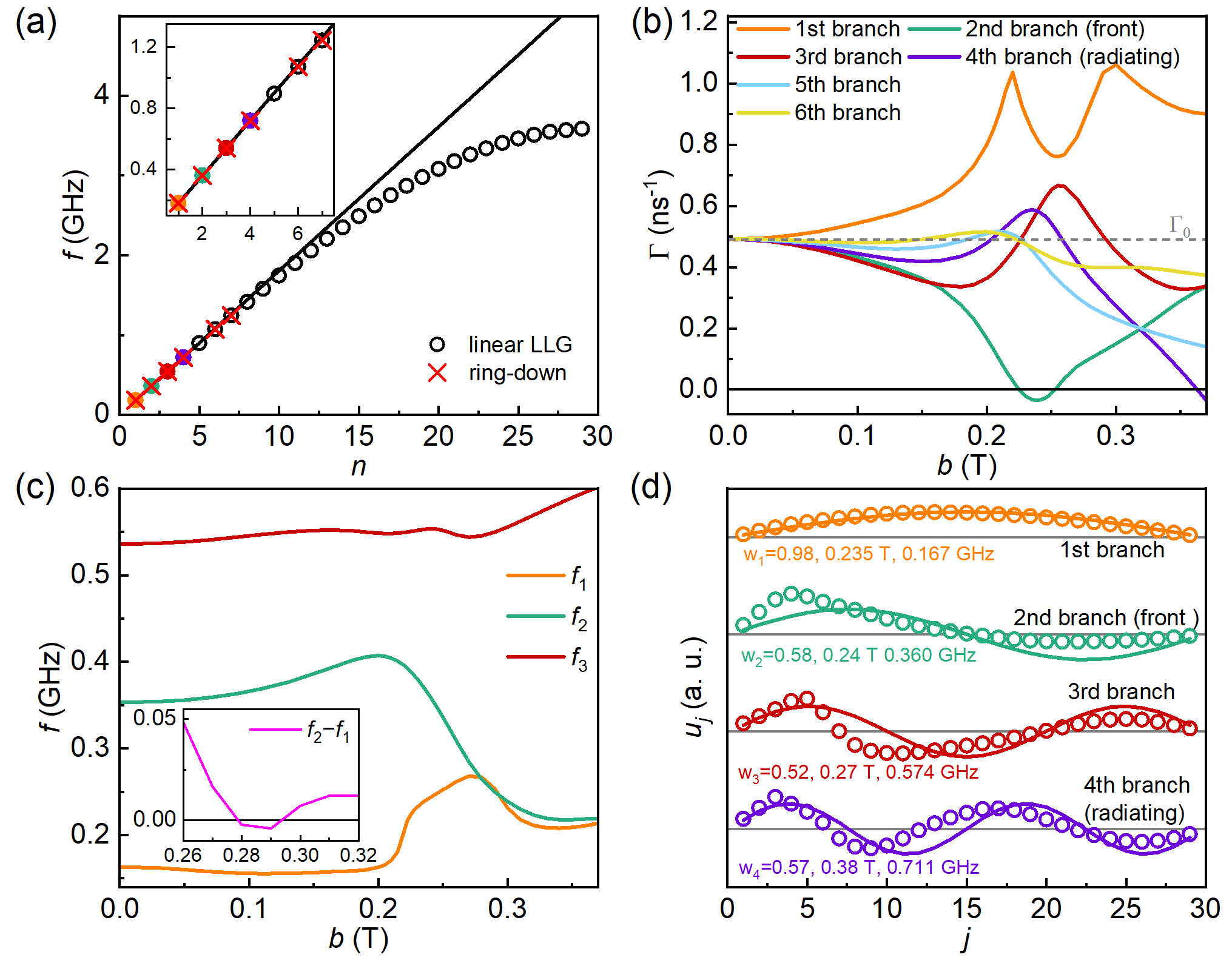}
\caption{Phason branches in the 29-kink wire. (a) Undamped eigenfrequencies \(f_n^{(0)}\) and ringdown peaks of the unpumped lattice. (b) Damping of branches 1--6 continued from zero drive at \(\alpha=0.0025\). Thicker segments mark instability. (c) Driven frequencies \(f_n(b)\) of branches \(n=1,2,3\). The inset shows \(f_2(b)-f_1(b)\). (d) Representative comb profiles plotted with their bare standing-wave components. The weights quantify the overlap at the displayed drive. A mode can retain its branch identity as its largest bare-mode component changes.}
\label{fig:4}
\end{figure}

The mode that first acquires gain also sets the frequency of the comb. To identify it, we continue the complex Floquet exponent from the \(n\)th undriven standing wave and check the spatial overlap at neighboring drives. Both damping and frequency enter this continuation. Two modes can approach the same frequency while their damping rates and their spatial character remain distinct [Fig.~\ref{fig:4}]. In the reference 29-kink wire at \(\alpha=0.0025\), the first unstable mode descends from branch 2 and is concentrated near the source. At stronger drive a second window opens on branch 4 near 0.363 T, producing a comb near 0.71 GHz. Separate damping scans also yield clean combs on branches 1 and 3. Thus the harmonic ladder supplies candidates for oscillation, but a given comb measures the frequency of the selected driven mode.

Expanding the displacement in bare modes, \(\delta u=\sum_na_ne_n\) with \(\mathbf K e_n=M\omega_n^2 e_n\), exposes the connection between frequency selection and force. Including the contact stiffness in \(\tilde{\bm{\Sigma}}=\bm{\Sigma}_F+\mathbf K_c\) gives
\begin{equation}
M(\lambda^2+2\Gamma_0\lambda+\omega_m^2)a_m=\sum_n\tilde\Sigma_{mn}(\lambda)a_n.
\end{equation}
In a diagonal approximation, \(\operatorname{Re}\tilde\Sigma_{mm}\) shifts the squared mode frequency by \(-\operatorname{Re}\tilde\Sigma_{mm}/M\). Its quadrature counterpart selects which branch overcomes the nearly common friction. In the CMT the front branch initially stiffens, crosses its bare frequency near 0.24 T, and softens further as the drive increases. Off-diagonal terms matter as the two lowest frequencies approach. Linearizing about a common frequency \(\bar\omega\) and evaluating the kernel there gives a local two-mode description, with \(\lambda=i\nu\), \(\nu=\Omega+i\Gamma\),
\begin{equation}
\nu_\pm=\frac{\tilde\nu_1+\tilde\nu_2}{2}\pm\sqrt{\frac{(\tilde\nu_1-\tilde\nu_2)^2}{4}+g_{12}g_{21}},
\end{equation}
where \(\tilde\nu_j=\omega_j+i\Gamma_0-\tilde\Sigma_{jj}/(2M\bar\omega)\) and \(g_{jk}=\tilde\Sigma_{jk}/(2M\bar\omega)\). For real effective couplings and equal diagonal damping, symmetric coupling splits the frequencies. A sufficiently strong antisymmetric coupling gives \(g_{12}g_{21}<0\). For a frequency detuning smaller than \(2\sqrt{-g_{12}g_{21}}\), the square root is imaginary and the splitting is in the damping. This simple limit illustrates how nonreciprocal static forces can bring frequencies together under drive.

The continued micromagnetic branches approach within 12 MHz above about 0.28 T while their damping rates remain well separated. Their profiles exchange standing-wave character, and branch 2 can lose its internal node. This resembles level attraction in dissipatively coupled systems \cite{ref54,ref55}. The measured approach alone neither locates an exceptional point nor explains the upper edge of the comb window, where the gain has already dropped below friction.

The spatial profiles identify two contributions to this evolution. The mean strain shifts elastic nodes toward the source. A string with this strain reproduces much of the node shift, while the localized magnon force additionally redistributes amplitude and generates relative phases between kinks (SM, Fig.~S4). Branch 4 in the short wire remains largely extended, with only \(26\%\) of its squared displacement on the first six kinks. Its traveling component provides the connection to the long-lattice regime.

\subsection{Boundary selection and the long-lattice crossover}

\begin{figure}[tbp]
\centering
\includegraphics[width=\linewidth]{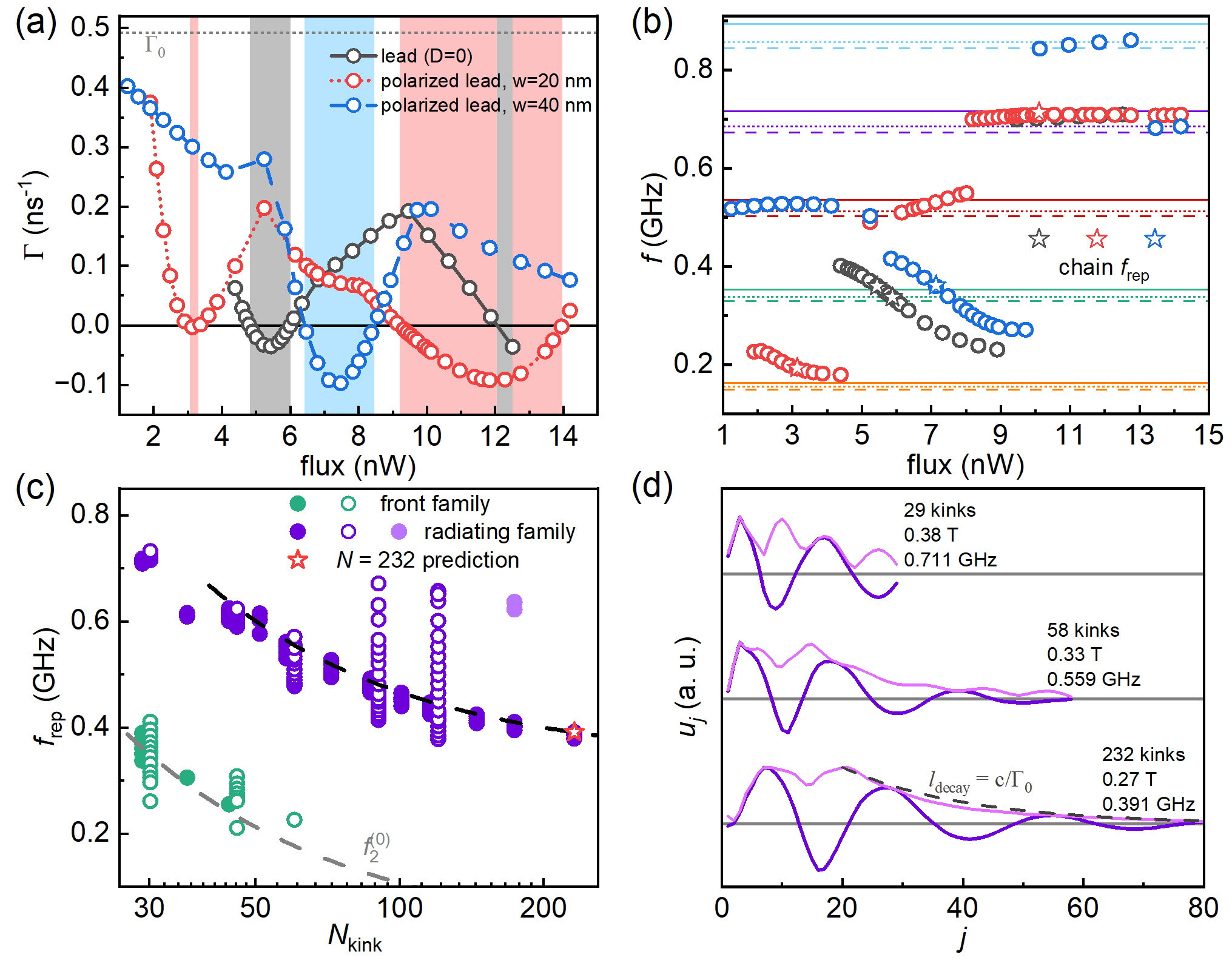}
\caption{Mode selection by termination and length. (a),(b) Damping and frequency of the least-damped phason versus launched power for \(D=0\) leads and field-polarized leads with 20- and 40-nm transitions. Shading marks instability. The higher-power reference window extends beyond the scan. Polarized-lead powers above 10.1 nW use an extrapolated calibration. Horizontal lines in (b) mark bare modes for the reference (solid), 20-nm (dotted), and 40-nm (dashed) terminations. Open stars show time-domain spacings. (c) Front and radiating families versus kink number. Gray dashes show the bare second-mode frequency \(f_2^{(0)}\), black dashes the empirical fit to radiating states, and the red open star its 232-kink prediction when fitted only to 58--174 kinks. Filled and open data symbols denote \(\alpha=0.0025\) and 0.002. The fit uses the largest oscillation in each sampled window. (d) Radiating displacement profiles. The dashed guide indicates an exponential attenuation length of approximately 22 kink spacings, the scale of \(c/\Gamma_0\). All panels use \(f_{\mathrm p}=24.67\) GHz, and (a), (b), and (d) use \(\alpha=0.0025\). The \(\alpha=0.0025\) points and radiating fit in (c) also appear in Fig.~2(d) of Ref.~\cite{ref1}.}
\label{fig:5}
\end{figure}

Changing the termination alters both the elastic boundary condition and the pumped magnon profile. We replace the \(D=0\) leads with leads of the same chiral material polarized by a transverse field that rises smoothly to 0.30 T. We compare the two devices at equal launched power because the lead itself sets the antenna efficiency [Figs.~\ref{fig:5}(a) and \ref{fig:5}(b)].

A 20-nm transition selects the first rung at onset, giving \(f_{\rm rep}\simeq0.193\) GHz, roughly half the reference spacing. At higher power the same termination selects the fourth rung. Widening the transition to 40 nm restores the second-rung onset near 0.361 GHz. The corresponding critical-damping estimates from the gain shift by at most about \(15\%\) at the tested pump. Boundary scattering can therefore change the selected frequency by a factor of two even when the balance between gain and intrinsic loss changes relatively little.

Length changes the nature of the oscillator. With the source end and interior spacing fixed, the short-lattice front family approximately follows the bare second mode through 44 kinks. A different family connects continuously to the fourth branch of the short wire [Fig.~\ref{fig:5}(c)]. From 51 kinks onward its oscillating front emits a phason wave into the interior. In the longer devices its phase speed is 706--738 m/s and its amplitude decays over 20--21 kink spacings [Fig.~\ref{fig:5}(d)]. A traveling elastic wave with amplitude damping \(\Gamma_0\) has decay length \(c/\Gamma_0\), about 22 spacings at the reference damping. Once the length appreciably exceeds this scale, the far boundary couples only weakly to the source region.

Two observations distinguish this radiating family from a standing wave of fixed index. Its dominant bare-mode weight falls to about 0.09 at 232 kinks, and its frequency decreases much more slowly than \(1/L\). At a common drive of 0.29 T, increasing the length from 72 to 232 kinks lowers the repetition frequency from 0.494 to 0.386 GHz. The fit \(f_{\rm rep}=(0.333+13.4/N_{\rm kink})\) GHz describes the sampled radiating states. Its intercept is an extrapolation. The traveling motion coexists with a stationary mean lattice position and fixed kink number within the simulated records (SM, Fig.~S5). The length dependence thus diagnoses the spatial regime of the oscillator, while the origin of its gain requires a response measurement.

\section{Damping threshold and range of the mechanism}

\subsection{Gain-friction competition}

The response calculation gives a natural threshold in the Gilbert parameter. At fixed damping, we maximize the front-mode gain \(\Gamma_m(b,\alpha)=\Gamma_0-\Gamma(b,\alpha)\) over drive. A clean instability window can open only if this maximum exceeds the intrinsic friction. Since the latter is approximately linear in \(\alpha\), the threshold satisfies
\begin{equation}
\alpha_c=\frac{\Gamma_m^{\max}(\alpha_c)}{\Gamma_0/\alpha}.
\end{equation}

\begin{figure}[bp]
\centering
\includegraphics[width=\columnwidth]{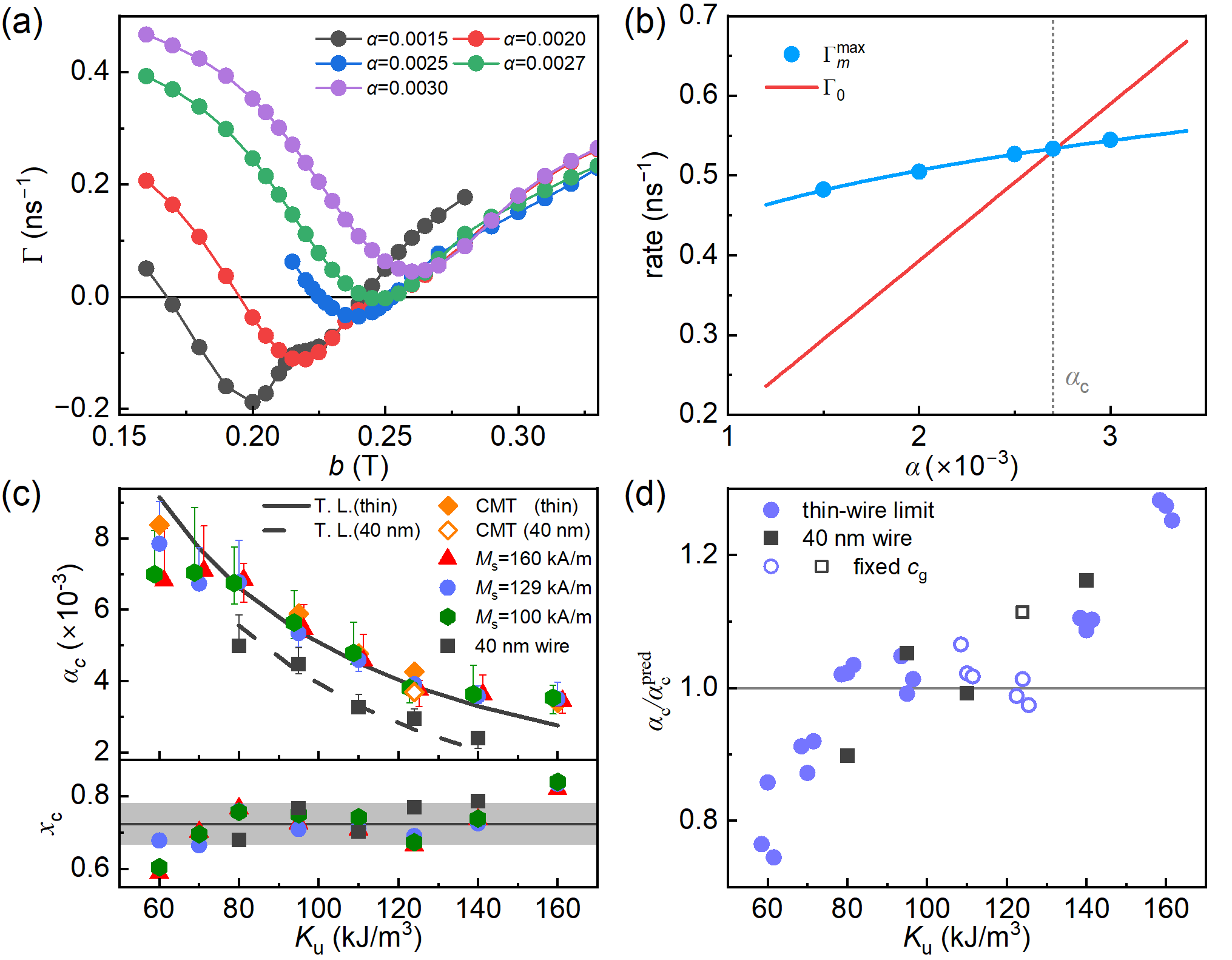}
\caption{Gain, friction, and the critical damping of the front mode. (a) Net damping versus antenna amplitude in the reference wire. (b) Peak magnon gain and intrinsic damping versus \(\alpha\). Their crossing sets the fixed-frequency threshold \(\alpha_c\). (c) The upper panel compares critical damping versus \(K_u\) for the thin-wire and 40-nm models. Bars bracket the chain thresholds over the specified drive range. Lines give Eq.~(\ref{eq:threshold}), and diamonds show CMT results. Thin-wire symbols are offset in \(K_u\) for clarity. The lower panel shows the loss-to-gap ratio \(x_c\) at the same thresholds. The band extends one standard deviation on either side of the mean over 29 parameter sets. (d) Ratio of the measured threshold to Eq.~(\ref{eq:threshold}). Open symbols mark lattice types used to calibrate \(c_g\). Panels (a) and (b) use the reference-wire Floquet scan underlying Fig.~4(b) of Ref.~\cite{ref1}.}
\label{fig:6}
\end{figure}

The damping curves in Fig.~\ref{fig:6}(a) illustrate this competition. For the reference wire, \(\Gamma_m^{\max}\) changes only from about 0.48 to 0.55 ns\(^{-1}\) over the damping scan. Its crossing with \(\Gamma_0\) gives \(\alpha_c=0.00272\) at the reference pump [Fig.~\ref{fig:6}(b)]. The near cancellation of gain and friction accounts for the strong sensitivity of the window to relatively small changes in the gain.

The two edges of the instability window respond differently to increasing damping. At the upper edge, the population of magnons stored in the front scales approximately as absorbed power divided by the magnon loss rate, suggesting the variable \(y=b^2/\alpha\). On the descending side of the gain maximum the calculated curves approximately collapse as \(\Gamma_m\simeq A_g/y\), with \(A_g=12.4\) T\(^2\) ns\(^{-1}\) (SM, Sec.~S5). Equating this expression to \(\Gamma_0\) cancels the Gilbert factor and gives
\begin{equation}
b_{H2}=\sqrt{\frac{A_g}{\Gamma_0/\alpha}}=0.251\ {\rm T},
\end{equation}
in agreement with the upper edge near 0.252 T over \(\alpha=0.002\)--0.0027. At the lower edge the pump has yet to penetrate the strained front, and the gain rises steeply as the static deformation changes. The collapse is less accurate there, and the onset moves to smaller drive as the damping decreases.

A practical estimate replaces the driven maximum by a fraction of the linear Bragg coupling, \(\Gamma_m^{\max}\simeq c_g\kappa/2\). Four preliminary calculations gave \(c_g=1.09\), fixed before the subsequent anisotropy scan. The resulting prediction is
\begin{equation}
\alpha_c^{\rm pred}=\frac{c_g\pi\Delta f_{\rm gap}}
{2(\Gamma_0/\alpha)}.
\label{eq:threshold}
\end{equation}

The upper panel of Fig.~\ref{fig:6}(c) compares this estimate with the largest Gilbert damping for which a qualifying comb appears at either sampled detuning below \(b=0.38\) T in reference field units. This drive ceiling was chosen after inspecting the wider scan to exclude additional high-drive branches. In the reference wire the scan gives 0.0029, compared with 0.0027 for the front mode at fixed pump frequency. We exclude the three calibration lattice types that recur in the scan when testing the prediction [Fig.~\ref{fig:6}(d)]. The rms relative deviation is \(7.5\%\) for \(K_u=80\)--140 kJ/m\(^3\) and \(14.5\%\) over the full range, with each scanned parameter set counted once (SM, Sec.~S5).

The same thresholds can be expressed in terms of the magnon linewidth, which is accessible without driving a phason into oscillation. The empirical loss-to-gap ratio at threshold is
\begin{equation}
x_c=\frac{\alpha_c(\eta/\alpha)}{\kappa}=0.72\pm0.06,
\end{equation}
where the spread is one standard deviation across all 29 parameter sets [Fig.~\ref{fig:6}(c), lower panel]. Since \(\eta/\pi\) is the Lorentzian power linewidth in ordinary frequency and \(\kappa=\pi\Delta f_{\rm gap}\), \(x_c\) compares that linewidth with the Bragg gap. It is an empirical screening measure. The response also depends on the phason mass and on the penetration of the pump into the finite mirror. The independently calibrated CMT captures the threshold trend but overestimates the reference-wire scan threshold by about \(26\%\). Mesh refinement was tested at fixed damping and matched detuning (Sec.~II~A). Its precision still requires a refined-mesh critical-damping scan.

\subsection{Bias-dependent mode competition and breakdown of the criterion}

\begin{figure}[tbp]
\centering
\includegraphics[width=\linewidth]{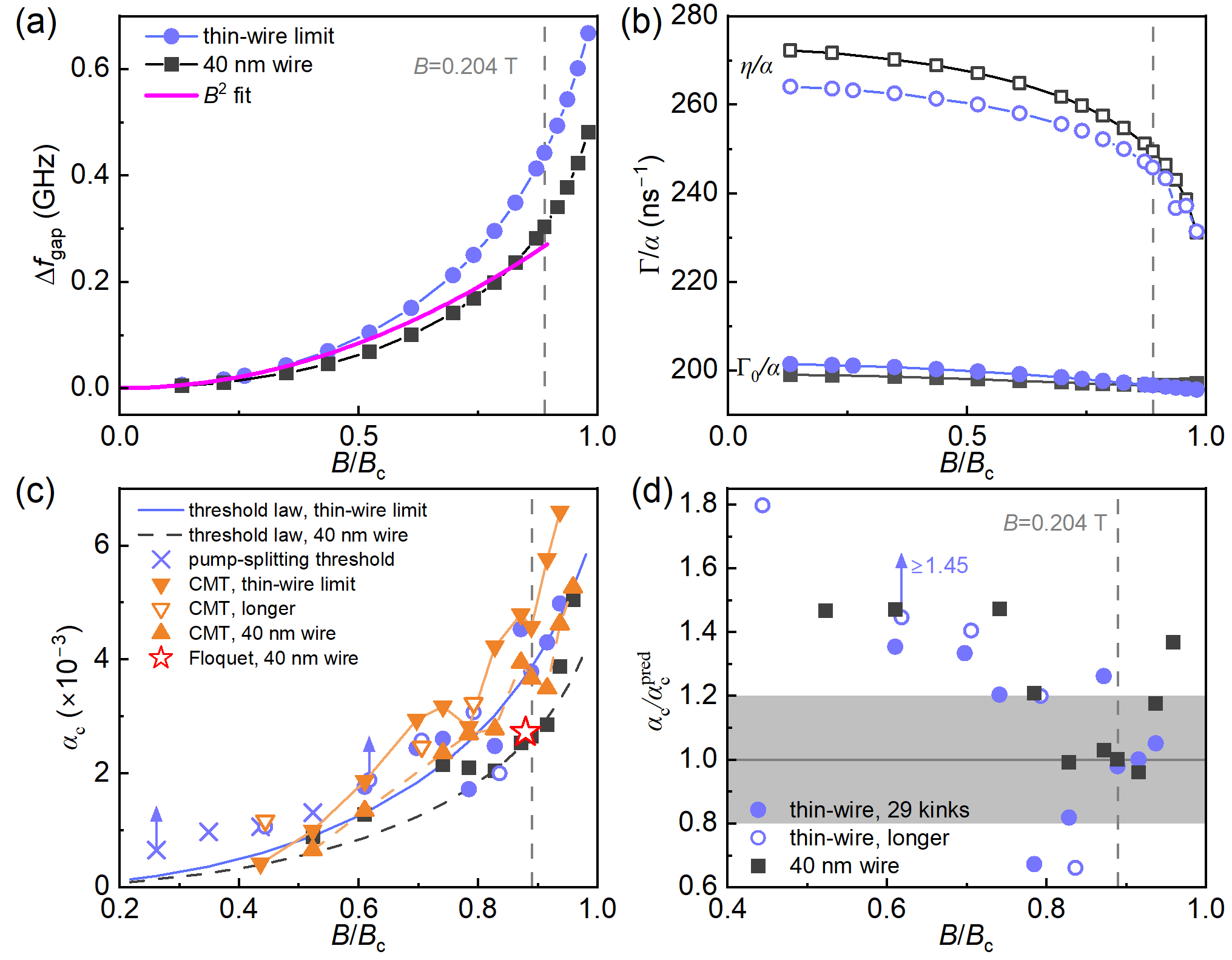}
\caption{Bias dependence of the gap and damping threshold. (a) Second-order magnon gap in the periodic thin-wire and 40-nm models. The spacing is \(1.2\%\) above the free equilibrium period at each bias. The magenta curve is the weak-bias quadratic fit. (b) Phason and magnon amplitude decay rates divided by \(\alpha\) (filled and open symbols, respectively). (c) Thresholds from Eq.~(\ref{eq:threshold}) (lines), the chain (symbols), and CMT recalibrated at each bias (orange). Crosses identify pump splitting, arrows lower bounds, and the star the reference-wire Floquet threshold. The thin-wire comparison retains the larger threshold at two pump positions. No settled thin-wire threshold was obtained at 0.22 or 0.225 T. (d) Thresholds normalized to Eq.~(\ref{eq:threshold}). Shading marks agreement within \(20\%\). Including the two calibration points at \(0.89B_c\) gives agreement for 10 of 15 points between \(0.78B_c\) and \(0.96B_c\). The vertical dashed lines mark the reference bias.}
\label{fig:7}
\end{figure}

The transverse bias separates the effects of magnetic scattering and elastic friction. At zero bias the ideal periodic helix has continuous screw symmetry. In its co-rotating frame the bulk linear operator is translation invariant, including the nonlocal magnetostatic kernel for a rigid square cross section. A finite bias introduces a modulation at \(q_0\) to first order in \(B\). Coupling \(+G\) and \(-G\), with \(G\simeq q_0\), requires either two such scatterings or a second harmonic of the deformed texture. Both processes give a second-order Bragg gap proportional to \(B^2\) at weak bias (SM, Sec.~S1). Other anisotropies can open gaps even at zero transverse bias \cite{ref41}.

Through the bias scan the gap thus changes nearly thirtyfold while the bare phason friction changes by only about \(3\%\) [Figs.~\ref{fig:7}(a) and \ref{fig:7}(b)]. We place the pump relative to the bulk gap at the actual spacing of each finite segment. Between \(0.78B_c\) and \(0.96B_c\), eight of the thirteen noncalibration points fall within \(20\%\) of Eq.~(\ref{eq:threshold}). The departures at lower bias reveal information lost in a gap-only estimate: the finite-mirror strength \(N_{\rm kink}a\kappa/v\) decreases and different modes compete for the pump.

At \(B=0.06\) T in the 29-kink thin-wire lattice, for example, the 27.12-GHz pump first splits into modes at 10.55 and 16.57 GHz. The lower daughter lies near the top of the broadened phason band. Only a sufficiently high sampling rate distinguishes it from a sub-GHz oscillation aliased into the measurement band. This competing three-wave channel is absent from the two-wave Bragg model. Lengthening the mirror can recover the low-frequency instability: a 116-kink lattice at 0.10 T supports a gradual phason comb with a critical damping near \(1.06\times10^{-3}\). At the other end of the scan, large static strain near \(B_c\) limits the harmonic-string approximation. These failures delimit the drive, length, and bias range in which the gap is an effective threshold indicator.

\subsection{Excitation, readout, and experimental scope}

The lead-driven instability requires roughly 5 nW of incident spin-wave power and a lead precession cone near \(23^\circ\) in the reference geometry. Conversion from this flux to applied microwave power requires the antenna efficiency. A direct readout is the reflected Stokes spacing as a function of drive at fixed pump frequency. Its shift with termination and its weak length dependence on the radiating branch probe the collective character of the oscillator.

Uniform excitation provides a physical control on the role of the scattering front. Near a standing-magnon resonance the pump couples throughout the segment, the mean displacement stays below 4 nm, and a standing phason of the whole segment becomes unstable. A three-wave estimate based on a pumped magnon and a discrete Stokes mode gives the order of magnitude of the threshold (SM, Secs.~S1 and S6). This resembles the resonant-decay route in a uniformly driven sliding spiral \cite{refLiu}, although the present segment remains pinned. The lower field required under uniform excitation and its polarization-dependent readout are properties of that geometry. The sideband-memory control established here applies to the lead-driven front.

The calculated spectra are deterministic. Their linewidths are limited by the record length, so predicting the linewidth of a physical comb requires thermal fluctuations and phase diffusion. Material damping, defect pinning, and heating will also enter an experimental threshold. Of the quantities calculated here, the reflected Stokes spacing and the linear gap and linewidth provide direct comparisons with a device of specified length and termination.

\section{Conclusions}

The feedback in a pinned chiral soliton lattice begins with a displacement-dependent Bragg phase. A displacement scatters the pump into sidebands. Their propagation through the deformed front returns a force with a component along the phason velocity. The CMT force kernel identifies this component, and an independent Floquet--Hill test shows that the front mode recovers positive damping when the sideband delay is removed. The frozen-front response contains a substantial relaxational contribution as well as overlapping magnon resonances.

At finite amplitude, the line-resolved Gilbert balance identifies the power sustaining the oscillation even when most of a sideband is absorbed before it reaches a lead. The moving Bragg phase then plays two roles in the CMT: its time average depletes the coherent carrier, and the reduced first-sideband coupling limits the gain. The selected phason fixes the spacing of the reflected sidebands. The termination can switch the first unstable standing mode, whereas in a long lattice a distinct branch radiates into the interior over a distance set by propagation loss. The reflected comb spacing thus measures the spatially selected collective motion as well as its drive-dependent frequency shift.

\begin{acknowledgments}
We acknowledge the financial support from the National Key Research and Development Program of China (Grant No. 2023YFA1406603, 2024YFA1408801) and the National Natural Science Foundation of China (Grant No. 12574125).
\end{acknowledgments}

\section*{Data availability}
The data supporting this study are publicly available in \cite{data2026}.

\appendix
\section{Proof and scope of the line-resolved energy identity}

Let \(\mathbf m_i(t)=\mathbf n_i(\theta_{\mathrm p},\theta_r)\), where \(\theta_{\mathrm p}=\omega_{\mathrm p}t\) and \(\theta_r=\omega_rt\), and let both phase arguments be \(2\pi\) periodic. For incommensurate frequencies, a long-time average equals the torus average. Because the Gilbert equation holds along a dense orbit, by continuity it holds at every point of the torus, with \(\dot{\mathbf n}_i=\omega_{\mathrm p}\partial_{\mathrm p}\mathbf n_i+\omega_r\partial_r\mathbf n_i\); this allows the two angular derivatives to be used as independent projection directions. Assume a conservative internal energy \(E[\mathbf n]\), an applied field depending only on \(\theta_{\mathrm p}\), and a time-independent damping profile \(\alpha_i\). Taking the cross product of the Gilbert equation with \(\mathbf n_i\) gives
\begin{equation}
\gamma\mathbf B_{\perp,i}
=\mathbf n_i\times\dot{\mathbf n}_i+\alpha_i\dot{\mathbf n}_i,
\end{equation}
where \(\mathbf B_\perp\) is the component of the total effective field perpendicular to the magnetization. Project onto \(\partial_r\mathbf n_i\) and sum over cells with their volumes. The conservative contribution is a derivative of the periodic energy with respect to \(\theta_r\), and its torus average vanishes. The applied-field contribution also vanishes because the field is independent of \(\theta_r\). Explicitly,
\begin{equation}
\begin{aligned}
\textstyle\sum_i\left\langle\frac{\partial E}{\partial\mathbf m_i}\cdot\partial_r\mathbf n_i\right\rangle&=\langle\partial_rE[\mathbf n]\rangle=0,\\
\textstyle\sum_i\langle\mathbf B_{{\rm ant},i}\cdot\partial_r\mathbf n_i\rangle&=\big\langle\partial_r\textstyle\sum_i\mathbf B_{{\rm ant},i}\cdot\mathbf n_i\big\rangle=0.
\end{aligned}
\end{equation}
Both reductions use periodicity. The energy derivative acts along the tangent to the unit sphere, and the antenna field is independent of \(\theta_r\).

The precessional contribution for a cell is
\begin{equation}
\begin{aligned}
\left\langle(\mathbf n_i\times\dot{\mathbf n}_i)
\cdot\partial_r\mathbf n_i\right\rangle
&=\omega_{\mathrm p}\left\langle\mathbf n_i\cdot
(\partial_{\mathrm p}\mathbf n_i\times\partial_r\mathbf n_i)\right\rangle\\
&=\frac{\omega_{\mathrm p}}{\pi}Q_i,
\end{aligned}
\end{equation}
where \(Q_i\) is the integer degree of the map from the two-torus to the unit sphere. If \(Q_i=0\) for each cell, only the dissipative term remains:
\begin{equation}
\sum_i\alpha_i\Delta V
\left\langle\dot{\mathbf n}_i\cdot\partial_r\mathbf n_i\right\rangle=0.
\end{equation}

Expand \(\mathbf n_i=\sum_{m,n}\mathbf c_{i,mn}e^{i(m\theta_{\mathrm p}+n\theta_r)}\). Parseval's theorem gives the bilinear form as \(\sum_{m,n}n(m\omega_{\mathrm p}+n\omega_r)|\mathbf c_{i,mn}|^2\). With \(\omega_{mn}=m\omega_{\mathrm p}+n\omega_r\), the three averages needed are
\begin{equation}
\begin{aligned}
\langle|\dot{\mathbf n}_i|^2\rangle&=\sum_{m,n}\omega_{mn}^2|\mathbf c_{i,mn}|^2,\\
\langle\dot{\mathbf n}_i\cdot\partial_r\mathbf n_i\rangle&=\sum_{m,n}n\,\omega_{mn}|\mathbf c_{i,mn}|^2,\\
\langle\dot{\mathbf n}_i\cdot\partial_{\mathrm p}\mathbf n_i\rangle&=\sum_{m,n}m\,\omega_{mn}|\mathbf c_{i,mn}|^2,
\end{aligned}
\end{equation}
since the Fourier coefficients of \(\dot{\mathbf n}_i\), \(\partial_r\mathbf n_i\), and \(\partial_{\mathrm p}\mathbf n_i\) are \(i\omega_{mn}\mathbf c\), \(in\mathbf c\), and \(im\mathbf c\). Combining conjugate indices, and using the conjugate-pair power defined in Sec.~III~C, gives \(\sum_{f_{mn}>0}nD_{mn}/f_{mn}=0\). Projection onto \(\partial_{\mathrm p}\mathbf n_i\) instead retains the antenna work. The geometric term again vanishes under the same assumption, yielding \(\sum_{f_{mn}>0}mD_{mn}/f_{mn}=P_{\rm pump}/f_{\mathrm p}\). Multiplication by the respective frequencies and addition recover \(\sum D_{mn}=P_{\rm pump}\).

For the phason relation, the \(m=0\), \(n>0\) terms contribute \(P_{\rm ph}/f_{\rm rep}\). Every remaining conjugate pair can be represented by its member with \(m\geq1\). Reversing both indices leaves the ratio \(n/f_{mn}\) unchanged, which explains why the signed denominator must be retained in this representation. Rearrangement gives the expression for \(P_{\rm ph}\) used in the main text. For the positive-frequency sidebands resolved here, Stokes orders supply power to the slow motion and anti-Stokes orders remove it. The carrier has \(n=0\) and therefore no weight in that relation.

When the first sideband pair dominates the frequency-weighted sum and the slow loss is concentrated at the fundamental, the phason relation reduces to
\begin{equation}
P_{\rm ph}\simeq\omega_r\left[\frac{D_{1,-1}}{\omega_{\mathrm p}-\omega_r}-\frac{D_{1,1}}{\omega_{\mathrm p}+\omega_r}\right]\simeq\frac{\omega_r}{\omega_{\mathrm p}}\left(D_S-D_{AS}\right).
\end{equation}
Here \(D_S=D_{1,-1}\) and \(D_{AS}=D_{1,1}\). The final approximation also uses \(\omega_r\ll\omega_{\mathrm p}\). The sign agrees with the linear force decomposition, although the powers here include Gilbert dissipation wherever a sideband is ultimately absorbed.

The zero-degree condition holds if the magnetization map of each cell omits any point of the sphere. It also follows by continuity along a smooth branch of tori born from the pump-periodic orbit. At the bifurcation the map is independent of the phason phase and has degree zero, which is invariant under a continuous deformation. The sampled trajectories with \(|m_z|\leq0.23\) are consistent with this condition. The derivation admits nonlocal conservative interactions and a spatially varying, time-independent Gilbert damping. Its two independent phase averages restrict it to quasiperiodic motion on the stated torus.

\end{document}